\documentclass{article}
\usepackage[T1]{fontenc}
\usepackage[utf8]{inputenc}
\usepackage{ismir}
\usepackage{amsmath,cite,url}
\usepackage[bookmarks=false]{hyperref} % bookmarks are incompatible with ismir.sty
\usepackage{graphicx}
\usepackage{color}
\usepackage{multirow}
\usepackage{booktabs}
\usepackage{enumitem}
\hypersetup{
    colorlinks=true,
    linkcolor=black,
    citecolor=black,
    urlcolor=blue!60!black
}

\usepackage{xurl}

\usepackage{fancyhdr}% Header/footer customisation
\usepackage{xcolor}% For coloured text
 
\title{Recovering Affective Signals in Baroque Opera: \\ A Comparative Evaluation of Human and LLM Annotation}

\twoauthors
  {Carlos Vaquero Patricio } {Instituto Complutense de Ciencias Musicales \\ \texttt{vaquerocarlos@gmail.com}}
  {Álvaro Torrente} {Instituto Complutense de Ciencias Musicales \\ Universidad Complutense de Madrid}

\def\authorname{C. Vaquero Patricio, and A. Torrente}

\begin{document}

\maketitle

\begin{abstract}
We investigate whether affective annotations of 18th-century opera aria texts can be predicted from symbolic musical features beyond chance-level. Leveraging the Metastasian repertoire, in which single libretti were set by dozens of composers, we analyse 1,668 distinct musical settings across 85 aria texts. Evaluating 19 conditions, we contrast human expert annotations against zero-shot LLM labelling (Gemma~3, Phi-4) over three label space types: human-defined, historically motivated (Descartes' taxonomy of passions), and LLM-proposed. Classification skill is assessed using symbolic music features under aria-grouped cross-validation, normalised against a stratified dummy baseline. While human schemes yield statistically significant but modest predictive signal (skill=0.024--0.045), Gemma~3 re-annotation more than doubles this performance. Notably, the best-performing conditions across historically motivated and LLM-proposed taxonomies achieve skill comparable to human schemes, suggesting that composers' choices reflect textual affect under multiple taxonomy designs with capable annotation. Negative silhouette coefficients across all conditions indicate that affective categories do not form geometrically coherent clusters, suggesting that Baroque composers realised the same affect through musically heterogeneous strategies. However, the significant recovery of text-derived labels indicates that affective distinctions encoded in Metastasio's aria texts remain detectable across diverse musical settings despite compositional variance.

% The abstract should be placed at the top left column and should contain about 150--200 words.
\end{abstract}

\section{Introduction}\label{sec:introduction}

In 18th-century Italian opera, the aria was a vehicle for the systematic enactment of human passion. Contemporary audiences were attracted not so much to the plot suspense---the dramas were often known by heart---but to the manner in which each passion was set to music and performed on stage \cite{torrente2024}. Among all librettists from that time, Pietro Metastasio represents the culmination of the Arcadian reform \cite{feldman2019opera}. Having written 26 \textit{drammi per musica}, Metastasio's librettos provided a perfectly balanced structure for the da capo aria that allowed composers and performers to explore specific affects in a well-defined structure~\cite{torrente2025primo}.

The theoretical foundations of this affective dramaturgy were explicitly Cartesian. Descartes' \textit{Les passions de l'âme} (1649) proposed a taxonomy of 49 passions organised around six basic emotions---\textit{wonder}, \textit{love}, \textit{hatred}, \textit{desire}, \textit{joy} and \textit{sadness}---that became the dominant conceptual framework for emotion theory throughout the 18th century \cite{descartes1649}. While the influence of Descartes on Metastasio has been traced \cite{torrente2024} and the broader reach of the \textit{Affektenlehre} (Doctrine of Affects) in Baroque music is well documented \cite{Mattheson}, quantitative evidence on how this passion theory shaped musical composition remains absent.

Affective annotation of opera seria arias poses challenges that are at once historical, psychological, and computational. Ground-truth sources are scarce, and there is no academic consensus on the concept of emotion or its categories: \cite{kleinginna1981} identified 92 different definitions of emotion in the English-language literature alone. Moreover, for historical repertoire, the challenge extends beyond taxonomic disagreement to identifying which affect annotations are reliable enough to be recoverable from musical features.

The most relevant prior computational work is the AriEmozione project \cite{fernicola2020,zhang2022}. AriEmozione~1.0 \cite{fernicola2020} introduced manual emotion annotations for opera librettos using six categories derived from Parrott's taxonomy \cite{parrott2001emotions} and evaluated automatic text-based classification.
% reaching a macro-averaged F1 of $\sim$0.47 at the verse level.
Musical scores played no role in either annotation or evaluation.\footnote{AriEmozione~2.0 \cite{zhang2022} extended the corpus using silver annotations derived from self-learning; we therefore use AriEmozione~1.0 as the primary human reference baseline.}

Related work by \cite{dennerlein2023} annotated 17 German dramatic texts from the 17th to early 19th century using a thirteen-category period-calibrated emotion scheme and reported moderate inter-annotator agreement (Cohen's $\kappa=0.4$--$0.5$), highlighting the difficulty of affective annotation in historical texts.

Using large language models for musicological annotation
of historical texts raises the question of whether the
historical and stylistic information implicit in their
training data can approximate expert human annotation.
Recent work on the internal geometry of LLM emotion
representations \cite{reichman2026} provides a useful
starting point. LLMs appear to encode emotion in a
low-dimensional, directionally stable manifold that
generalises across languages, styles, and layers. Its
persistence in out-of-distribution settings, including
historical German drama, suggests that these affective
representations may transfer, at least partially, to
historically remote material.

Taxonomy design may therefore matter beyond mere cardinality. A generic psychological scheme offers little guidance on how emotion categories relate to the stylistic and affective conventions of opera seria, whereas an expert musicological taxonomy embeds such domain knowledge directly in its label structure. In this way, the annotation scheme can act as a conduit for musical grounding, partially compensating for the gap between the model's general affective representations and the specialised knowledge of a trained expert in musical dramaturgy. Whether this translates into measurable improvements in annotation quality is a central question of this study.

\subsection{Research questions}

The present work focuses on affective categories as compositional intentions encoded in score and libretto---not on the emotional responses they may have produced in listeners. Against this background, the paper addresses three questions:

% We treat affective categories as compositional intentions encoded in score and libretto rather than listener responses, and address three questions:

\begin{itemize}[leftmargin=*, nosep]
% \item Is the emotional connotation of the aria lyrics, as captured by affective annotations, reflected in compositional choices and recoverable from symbolic musical features beyond chance levels?
% \item Do annotations of historical opera arias capture affect that is statistically recoverable from the musical feature space, beyond what a label-frequency baseline can account for?
\item Can affective annotations of aria lyrics be predicted from symbolic musical features beyond a label-frequency baseline?
\item Does taxonomy design ---expert Baroque versus generic psychological categories---affect classification skill, and does LLM annotation improve on human annotation under the same taxonomy?
\item How does performance vary across LLM models and taxonomy families?
\end{itemize}

We evaluate emotion prediction of 1,668 aria music compositions under 19 annotation conditions on 85 aria texts. Conditions are grouped into taxonomy families according to the origin of the label space and its structural properties. Rather than treating each annotation as a separate ground truth, we contrast human-designed taxonomies with historically motivated and text-induced alternatives to assess how taxonomy design and annotation strategies interact with predictive performance.

% --- 2. MATERIALS AND METHODS ------------------------------------------------
\section{Materials and Methods}

\subsection{The Didone Corpus}
\label{sec:corpus}

The study uses the Didone Corpus \cite{didone_2024}, a collection of operatic arias drawn from
Pietro Metastasio's five most popular \emph{drammi per musica}: \emph{Didone
abbandonata} (1724), \emph{Alessandro nell'Indie} (1730), \emph{Artaserse}
(1730), \emph{Adriano in Siria} (1732), and \emph{Demofoonte} (1733).

This repertoire offers an unusually controlled comparative framework:
the same aria texts are realised by different composers in different musical
idioms, while the dramatic context of each aria remains constant across settings.

As characteristic of the tripartite structure (A--B--A$'$) of this genre,
most arias in the Didone Corpus have two main verses (stanzas) corresponding to sections A and B, which may express different or contrasting emotions. The first stanza is demarcated by both a verso tronco
(a line with an accented final syllable) and a perfect authentic
cadence in the tonic key. In many scores, this boundary is
also marked by the word \textit{Fine}. The second stanza then
forms the B section before the eventual Da Capo return (A$'$). Only the A section is used in this study. All aria texts were retrieved from the music scores from the Didone Corpus. The language of the arias was Italian as originally written by Metastasio. 
 
To ensure representativeness at both the aria and label levels, two filtering criteria were applied: only arias with at least ten compositional settings were retained, ensuring sufficient within-aria musical variation; and, within
each condition, only affective
labels assigned to at least three distinct aria texts were retained, ensuring
that label-level estimates are not driven by the idiosyncrasies of individual
texts. 

% To illustrate the annotation challenge, consider the following aria text used in the experiment from \textit{Didone abbandonata}: 

As an example of the aria texts annotated, consider the following stanza from
\textit{Didone abbandonata}: \textit{Già si desta la tempesta, ha nemici i
venti e l'onde: io ti chiamo in su le sponde e tu resti in mezzo al mar}
(``Already the storm is rising, the winds and waves are hostile: I call to
you from the shore, and you remain in the middle of the sea'').

% \begin{quote}
% \textit{Già si desta la tempesta, ha nemici i venti e l'onde: io ti chiamo in su le sponde e tu resti in mezzo al mar}  

% (``Already the storm is rising, the winds and waves are hostile: I call to you from the shore, and you remain in the middle of the sea'').
% \end{quote}

\subsection{Human annotations}
\label{sec:human}

Three human-defined annotation schemes serve as primary reference points. All human annotators worked exclusively on libretto text, annotating each aria stanza independently. Musical scores played no role in the annotation process.

\begin{itemize}[leftmargin=*, nosep]
    \item {AriEmozione~1} is a compact six-category taxonomy (\textit{sadness}, \textit{anger}, \textit{admiration}, \textit{love}, \textit{fear}, \textit{joy}) derived from Parrott's hierarchical emotion classification \cite{parrott2001emotions}. Annotations were collected by two researchers within the framework of the AriEmozione project \cite{zhang2022, fernicola2020}, which targeted automatic text-based classification of affective content in opera librettos. 

    \item{Annotator~A  and Annotator~B} are higher-granularity schemes produced independently by two experts in music dramaturgy familiarized with the Didone Corpus. These annotations are grounded in the Cartesian tradition of passions (systematised for musical discourse by Mattheson), and were produced with close attention to the dramatic position and rhetorical content of each aria within its opera. For the aria A sections and files concerning this study, Annotator A originally contained a total of 32 different categories, while Annotator B contained a total of 40 different categories (treating compound labels as distinct classes in both cases). Annotator A applied no compound labels (0/1{,}158), while Annotator B did so in 4.8\% of cases (48/1{,}007), with only one recurring pair (`\textit{despair/sadness}'). 

\end{itemize}

% -------------------------------------------------------
\subsection{LLM annotations}
\label{sec:llm}
% -------------------------------------------------------
 
Large language models are used as text-based annotators operating on aria
texts and opera title metadata. They are employed in two roles: assigning
emotion labels to arias under a specified taxonomy, and inducing candidate
taxonomies directly from aria texts. As in the Human annotation schemes, 
LLMs never access symbolic-music features and play no role in the downstream predictive models.

We evaluate two open weight, decoder-only transformer language models: Gemma 3 (12B) \cite{gemmateam2025} and Phi-4 (\textasciitilde 14B) \cite{abdin2024phi4}. Both models are executed locally under 4-bit quantization, prioritizing offline inference and strict reproducibility over model scale. To minimise sampling variance, all LLM calls use deterministic decoding (zero temperature with fixed random seeds)~\cite{zheng2023judging}, and identical prompt structures and post-processing rules are applied across conditions. Differences between LLM-based conditions therefore reflect either the source model or explicit constraints on taxonomy size, rather than prompt variability. For each aria, the model receives the opera title, the aria text, and a numbered list of admissible emotion labels. It is instructed to return a single JSON object containing the aria identifier,
exactly one label from the provided list, and a confidence score.

The following definitions of the annotation label space are considered:

\begin{itemize}[leftmargin=*, nosep]
\item{\textbf{LLM-HumanTax}}
%Human reference

The LLM annotates each aria using the label set of a given human scheme
(AriEmozione~1, Annotator~A, or Annotator~B) as the taxonomy. This produces
a direct comparison between human annotation and LLM annotation under
identical input label spaces, isolating the effect of annotator origin while holding
taxonomy design constant. 

\item{\textbf{LLM-Proposed-SmallTax}}
%Human SmallTax

The LLM first generates its own label set by reading a sample of ten aria
texts, producing $n$ distinct English emotion expressions, with the six
AriEmozione~1 categories excluded to prevent the model from regenerating the
reference taxonomy; several of these (e.g.\ \textit{anger}, \textit{sadness})
also rank among the most frequent labels independently chosen by both
Annotator~A and Annotator~B, so their exclusion additionally steers the
induced vocabulary away from the affect words on which the human schemes most
often converge. The number of induced labels is matched to a given human
reference scheme's cardinality, enabling a controlled comparison at equivalent
granularity. The LLM then annotates all arias using this self-generated label
set, testing whether a vocabulary induced without reference to any human
taxonomy still recovers comparable predictive signal.

% The LLM first generates its own label set by reading a
% sample of ten aria texts, producing $n$ distinct English
% emotion expressions, excluding only the six AriEmozione~1
% categories: several of these (e.g., \textit{anger},
% \textit{sadness}) recur among the most frequent labels
% independently chosen by both Annotator~A and
% Annotator~B. Annotator~A/B's larger
% vocabularies (13 and 11 surviving categories,
% respectively) carry no comparable risk of trivial
% reconstruction and are left unrestricted. The number of
% induced labels is matched to a given human reference
% scheme's cardinality, enabling a controlled comparison at
% equivalent granularity. The LLM then annotates all arias
% using this self-generated label set, testing whether a vocabulary induced without reference to
% any human taxonomy still recovers comparable predictive
% signal.

\item{\textbf{LLM-DescartesTax}}
%LargeTax (Descartes-based)

The LLM annotates using a historically motivated vocabulary of 92 affective descriptors extracted from the Cartesian taxonomy described in \cite{torrente2024}, reduced to the labels the model assigned at least once; both models converge to 7--8 categories.

\item{\textbf{LLM-Proposed-LargeTax}}
%Agnostic LargeTax (LLM -induced)

The LLM generates its own label set following the same agnostic induction procedure as LLM-Proposed-SmallTax, matching the number of induced labels to the number of consolidated labels retained by each model under LLM-DescartesTax. This enables a controlled comparison between the historically motivated vocabulary and a model-induced one at equivalent cardinality.
\end{itemize}

\smallskip
Compound labels count as a single class each; they
appear in the LLM-HumanTax and LLM-DescartesTax
vocabularies because they are inherited from the reference
schemes themselves --- the human annotators' own labels,
or the Cartesian taxonomy. LLM-Proposed
vocabularies, by contrast, are generated directly by the model under an
explicit 1--3-word instruction, rather than selected from a pre-existing
list.

Across all conditions, taxonomy generation and predictive evaluation are explicitly 
separated. At evaluation time, labels assigned to fewer than three distinct 
aria texts are excluded, applying the same threshold used for human annotations and 
avoiding per-class F1 estimates driven by singleton support.

% -------------------------------------------------------
\subsection{Musical Features}
\label{sec:features}
% -------------------------------------------------------

\noindent\textbf{Feature extraction.}
Musical features were extracted from MusicXML scores of the Didone Corpus using \texttt{musif}~\cite{llorens2023}. Features span six 
musical dimensions: Core, Harmony, Melody, Rhythm, Dynamics, and Texture. Following cleaning (handling missing/infinite values and one-hot encoding), the final preprocessed matrix consists of 1,668 compositions and 16,713 features.
All features are extracted at the composition level, yielding a single global feature vector per compositional setting. This representation captures distributional properties but discards sequential structure; sequential models ~\cite{panda2023, hung2021emopia, hu2026revisiting} are a natural extension but fall outside this study's scope.

\noindent\textbf{Dimensionality reduction.}
Features were grouped into six modules by musical role: Core, Harmony, Melody,
Rhythm, Dynamics, and Texture. Each module was independently scaled (zero mean,
unit variance) and reduced via PCA with per-module component caps. Global PCA yielded inferior results, as high-dimensional modules dominated the feature space and tail components captured noise over signal. Per-module caps were
therefore adopted as an empirically validated regularisation that enforces
representational balance across modules. Four modules were cap-bound---Texture (1,402\,$\rightarrow$\,40, 35.3\%),
Melody (12,727\,$\rightarrow$\,35, 56.1\%),
Harmony (1,971\,$\rightarrow$\,30, 48.8\%), and
Rhythm (359\,$\rightarrow$\,35, 34.5\%)---reflecting flat variance spectra with no clear scree break;
Core (70\,$\rightarrow$\,18, 90.3\%) and
Dynamics (143\,$\rightarrow$\,29, 90.2\%) met the 90\% target without
constraint. The resulting feature matrix comprised 187 dimensions, yielding
a sample-to-feature ratio of 8.9:1 on the full corpus and 4.7:1 on the
smallest analytical subset.

\noindent\textbf{Outlier detection.}
Per-aria composition outliers were identified using a hybrid ensemble of three
anomaly detectors applied independently per aria: (i)~Mahalanobis distance
with Ledoit--Wolf covariance shrinkage; (ii)~One-Class SVM with RBF kernel
and $\nu = 0.1$; and (iii)~Local Outlier Factor with $k = \min(4,\, n-1)$
neighbours. A weighted hybrid score was computed as $\alpha M + \beta\,
\mathrm{OC} + \gamma L$, with weights tuned per aria by minimising the
Kullback--Leibler divergence between the hybrid-score distribution and a
reference uniform distribution. Compositions above the resulting dynamic,
percentile-based threshold were flagged as outliers.

All arias contained outliers, ranging from 1 to 4 compositions per
aria. Both with- and without-outlier conditions were computed as a
sensitivity check. Differences are small on average (mean
$|\Delta\text{skill}| = 0.009$) but not uniform: sensitivity varies by
condition rather than by annotator origin, and this includes the top
human result --- AriEmozione~1 drops from 0.045 to 0.023 ($p=0.042$),
nearly halving skill. This unevenness extends to the human--LLM gap: AriEm1$\times$Phi-4 
loses significance entirely (0.034 to 0.005, $p=0.278$), while  AriEm1$\times$Gemma 
remains comparatively stable (0.112 to 0.098, $p=0.002$). Without-outliers results are reported 
throughout, though the headline human number should be read with this sensitivity in mind.

\subsection{Classification and Evaluation}
\label{sec:classification}

The central experiment asks whether the emotional content of aria texts,
as captured through affective annotation, is reflected in the musical
feature space, and whether this depends on taxonomy design, annotator origin, or LLM model choice. For each of the 19 annotation
conditions, a classifier is trained on the symbolic music features and
evaluated on its ability to predict the assigned emotion label. All conditions
share an identical pipeline, so that differences in performance can be
attributed solely to the annotation scheme rather than to modelling choices.

\noindent\textbf{Classifier.} 
Affective category classification was performed using Logistic Regression with
$\ell_2$ regularisation ($C = 1.0$, solver = SAGA, max\_iter = 5000),
preceded by standard scaling, with class-weight balancing to mitigate
imbalance. Each aria yields multiple segment-level feature vectors; all
compositions from a given aria appear exclusively in either the training or
the test set, preventing aria-identity leakage by construction. Model
performance was evaluated using 10 repeated aria-grouped shuffle splits
(80\% train / 20\% test). To verify that conclusions do not depend on
classifier choice, results were replicated using an RBF-SVM and a Random
Forest on identical splits.

\noindent\textbf{Baseline and skill score.} 
A block-permutation dummy classifier served as the baseline: at each split,
label identities are randomly permuted and the mapping applied consistently to
all test samples, preserving the label count structure while destroying
semantic signal. Classification \textit{skill} was quantified as: $(F1_{\text{model}} - F1_{\text{dummy}}) / (1 - F1_{\text{dummy}})$.

Skill equals zero when the model matches the baseline, is negative when it
underperforms, and approaches one as performance improves relative to the
remaining headroom. We report macro-averaged F1 for interpretability and use
skill as the primary comparative metric, since it normalises for differences
in class cardinality and imbalance across conditions. We compute 95\%
bootstrap confidence intervals over split-level scores and assess statistical
significance using paired one-tailed Wilcoxon signed-rank tests ($H_1$: model$>$dummy).
 
\noindent\textbf{Semantic validity metrics.}
Three complementary metrics assess the geometric structure of each annotation scheme. The \textit{silhouette coefficient} measures within-category cohesion as the normalised difference between a composition's mean distance to other compositions sharing its label and its mean distance to the nearest other category. Positive values indicate geometrically coherent clusters. The \textit{inter-centroid cosine distance} measures between-category separation as the mean pairwise cosine distance between label centroids in the PCA feature space, complementing the silhouette by distinguishing compact clusters from diffuse but separable ones. The \textit{Adjusted Rand Index} (ARI) evaluates structural agreement across pairs of annotation schemes, bypassing label nomenclature ($1{=}$identical
aria grouping, $0{=}$chance-level agreement, ${<}0{=}$systematically opposite). ARI was computed only for scheme pairs sharing at least 10 aria texts.

\section{Results}

We evaluated emotion prediction across 19 conditions grouped into five
taxonomy families, comparing Gemma~3 and Phi-4 as the primary annotators.
Table~\ref{tab:full_results} reports full results for all conditions. The
primary metric throughout is the normalised skill score relative to a
stratified dummy baseline, computed without outliers.

\begin{table*}[t]
\centering
\small
\setlength{\tabcolsep}{4pt}
\begin{tabular}{@{}|l|l|l|l|l|l|l|l|l|@{}}
\hline
\textbf{Condition} & \textbf{K} & \textbf{Imb.} & \textbf{F1} & \textbf{Dummy} & \textbf{Skill} & \textbf{95\% CI} & \textbf{$p$} & \textbf{Sil.} \\
\hline
\textit{Human annotations} & & & & & & & & \\
\quad AriEmozione~1        &  6 &  6.76 & 0.190 & 0.152 & $+$\textbf{0.045} & [0.025, 0.068] & 0.003 & $-$0.077 \\
\quad Annotator~A          & 13 &  6.12 & 0.076 & 0.053 & $+$0.024 & [0.009, 0.042] & 0.005 & $-$0.097 \\
\quad Annotator~B          & 11 &  3.36 & 0.096 & 0.062 & $+$0.036 & [0.012, 0.064] & 0.010 & $-$0.121 \\
\hline
\textit{LLM-HumanTax} & & & & & & & & \\
\quad AriEm1 $\times$ Phi4    &  5 &  4.77 & 0.198 & 0.169 & $+$0.034 & [0.011, 0.058]    & 0.010 & $-$0.017 \\
\quad AriEm1 $\times$ Gemma   &  5 &  4.81 & 0.272 & 0.181 & $+$\textbf{0.112} & [0.089, 0.135]    & 0.001 & $-$0.032 \\
\quad AnnA $\times$ Phi4      &  9 &  6.05 & 0.113 & 0.096 & $+$0.019 & [$-$0.003, 0.042] & 0.065 & $-$0.107 \\
\quad AnnA $\times$ Gemma     &  9 &  6.46 & 0.133 & 0.089 & $+$0.048 & [0.038, 0.060]    & 0.001 & $-$0.095 \\
\quad AnnB $\times$ Phi4      &  9 &  7.19 & 0.101 & 0.088 & $+$0.014 & [$-$0.004, 0.031] & 0.097 & $-$0.053 \\
\quad AnnB $\times$ Gemma     &  7 &  5.87 & 0.127 & 0.112 & $+$0.017 & [0.003, 0.032]    & 0.032 & $-$0.079 \\
\hline
\textit{LLM-Proposed-SmallTax} & & & & & & & & \\
\quad AriEm1 $\times$ Phi4    &  6 &  4.34 & 0.153 & 0.138 & $+$0.017 & [0.001, 0.034]    & 0.065 & $-$0.064 \\
\quad AriEm1 $\times$ Gemma   &  6 &  4.32 & 0.209 & 0.154 & $+$\textbf{0.064} & [0.039, 0.088]    & 0.002 & $-$0.030 \\
\quad AnnA $\times$ Phi4      & 10 &  5.51 & 0.095 & 0.072 & $+$0.024 & [0.009, 0.039]    & 0.014 & $-$0.095 \\
\quad AnnA $\times$ Gemma     & 12 &  8.44 & 0.077 & 0.061 & $+$0.017 & [0.000, 0.033]    & 0.042 & $-$0.078 \\
\quad AnnB $\times$ Phi4      & 12 &  3.22 & 0.109 & 0.063 & $+$0.050 & [0.028, 0.073]    & 0.002 & $-$0.114 \\
\quad AnnB $\times$ Gemma     & 10 &  3.92 & 0.082 & 0.067 & $+$0.015 & [$-$0.000, 0.032] & 0.116 & $-$0.104 \\
\hline
\textit{LLM-DescartesTax} & & & & & & & & \\
\quad Phi4   &  8 & 13.62 & 0.144 & 0.099 & $+$\textbf{0.050} & [0.028, 0.074]    & 0.005 & $-$0.137 \\
\quad Gemma  &  7 &  8.91 & 0.137 & 0.129 & $+$0.008 & [$-$0.029, 0.043] & 0.348 & $-$0.066 \\
\hline
\textit{LLM-Proposed-LargeTax} & & & & & & & & \\
\quad Phi4   &  7 & 10.22 & 0.146 & 0.117 & $+$\textbf{0.032} & [0.019, 0.044]    & 0.002 & $-$0.054 \\
\quad Gemma  &  7 &  4.68 & 0.144 & 0.117 & $+$0.031 & [0.015, 0.047]    & 0.010 & $-$0.049 \\
\hline
\end{tabular}
\caption{Full results (Logistic Regression, aria-grouped splits, without outliers).
\textbf{K}: number of classes after support filtering ($m \geq 3$ aria texts per label);
\textbf{Imb.}: majority/minority class ratio;
\textbf{Skill}: normalised skill score $(F1_{\text{model}} - F1_{\text{dummy}}) / (1 - F1_{\text{dummy}})$;
\textbf{Sil.}: mean silhouette coefficient in the PCA feature space.
$p$-values from paired one-tailed Wilcoxon signed-rank tests (model $>$ dummy) across 10 splits.
Boldface skill scores indicate the highest value per family.}
\label{tab:full_results}
\end{table*}

\subsection{Human baselines}

All three human annotation schemes yield statistically significant skill,  confirming that the emotional content of the libretto,
as captured through annotation, is reflected in the symbolic feature
space at above-chance levels. AriEmozione~1 achieves the highest skill ($0.045$, $95\%$ CI $[0.025, 0.068]$), followed by Annotator~B ($0.036$, $[0.012, 0.064]$) and Annotator~A ($0.024$, $[0.009, 0.042]$). AriEmozione~1's higher absolute $F1$ reflects its coarse six-label taxonomy: its dummy baseline ($0.152$) far exceeds those of Annotator~A and B ($\approx 0.057$), indicating much of its raw $F1$ is attributable to class frequency. Per-label analysis confirms this: in AriEmozione~1, dominant \textit{sadness} sits at chance (skill\,=\,$-0.006$), while \textit{love} and \textit{anger} drive performance. For Annotator~B, \textit{love} and \textit{confidence} carry the signal; for Annotator~A, only \textit{irresolution} shows clearly positive skill. 

\subsection{LLM-HumanTax}

The highest observed skill is obtained by AriEmozione~1 $\times$ Gemma
(skill\,=\,0.112 [0.089, 0.135], $p = 0.001$), driven by \textit{fear}, \textit{admiration},
and \textit{anger}, while \textit{sadness} contributes only 0.019 despite its high raw F1.
AriEmozione~1 $\times$ Phi-4 also reaches significance, driven almost
entirely by \textit{anger}, while \textit{sadness} returns a significant negative skill.
Annotator~A $\times$ Gemma (0.048, $p = 0.001$) is distributed across
low-prevalence labels while dominant labels are near zero; AnnA $\times$
Phi-4 does not reach significance. For Annotator~B, however, neither model
achieves meaningful skill: Gemma yields skill\,=\,0.017 ($p = 0.032$) and
Phi-4 skill\,=\,0.014 ($p = 0.097$), both well below the human baseline of
0.036, and with confidence intervals close to zero.

\subsection{LLM-Proposed-SmallTax}

Gemma leads on the AriEmozione~1-matched condition (0.064 [0.039, 0.088],
$p = 0.002$) with a genuinely distributed per-label profile across \textit{disgust},
\textit{guilt}, \textit{surprise}, and \textit{shame}---in contrast to AriEm1 $\times$ Phi-4 (non-significant), where the dominant \textit{contempt} label returns strongly
negative skill. For Annotator~A, both models reach modest significance.
Phi-4 achieves one of the study's higher scores under Annotator~B
(0.050, $p = 0.002$), with four labels contributing positively; Gemma fails
to reach significance, with the two most frequent labels both negative.

\subsection{LLM-DescartesTax}

In LLM-DescartesTax, Phi-4 achieves skill\,=\,0.050 ($p = 0.005$),
exceeding the human maximum. Success is driven by \textit{boldness}; conversely, the modal `\textit{sadness/contempt}' label (42\%) is significantly negative. Gemma fails to reach significance ($p = 0.348$), the largest
inter-model divergence in the study: its modal \textit{sadness} label yields the study's most pronounced negative value ($-0.222$),
while only \textit{remorse} contributes positively. 

\subsection{LLM-Proposed-LargeTax}

In LLM-Proposed-LargeTax, both models reach comparable significance—the most balanced
inter-model result across all families—each driven by two
medium-prevalence labels while their dominant label is negative.

\medskip

Of the 16 LLM conditions, 11 achieve significance: Gemma's six successful runs are concentrated in compact label spaces, whereas Phi-4's five are distributed more broadly across taxonomy families. Per-label skill analysis confirms
that overall skill is driven by a small number of recoverable labels in
most conditions, with modal labels at or below chance in every scheme.
The exception is AriEmozione~1 $\times$ Gemma, where \textit{fear}, \textit{admiration},
and \textit{anger} all return clearly positive per-label skill, confirming that
its advantage reflects genuinely distributed discriminability across
medium-prevalence labels rather than a single dominant one.

\subsection{Diagnostic checks}
\label{sec:diagnostic_checks}
Silhouette coefficients are uniformly negative across all 19 conditions
(range: $-$0.017 to $-$0.137), indicating that no taxonomy produces
geometrically coherent clusters in the musical feature space. Mean
inter-centroid distances range from 0.69 to 0.98, confirming that
affective categories occupy distinct regions on average, but with
within-category scatter too large for clean separation. Conditions with
the highest skill show the least negative silhouettes --- AriEmozione~1 $\times$ Gemma ($-$0.032) and AriEmozione~1 $\times$Phi-4 ($-$0.017) --- suggesting discrimination relies on diffuse
boundaries rather than compact clustering. Pairwise ARI confirms weak
agreement between all three human schemes (Annotator~A vs B: 0.363;
AriEmozione~1 vs Annotator~A: 0.306; vs Annotator~B: 0.171). Gemma's
Proposed-Small taxonomy conditions show the highest inter-scheme
agreement in the study (0.546), above the equivalent Phi-4 pair (0.387).
LogReg outperforms SVM and RF in 15 of 19 conditions
($\rho_{\text{LogReg,SVM}} = 0.764$, $p < 0.001$;
$\rho_{\text{LogReg,RF}} = 0.142$, $p = 0.561$), confirming that
condition rankings are robust to classifier choice for LogReg and SVM,
while RF fails under the present class imbalance. Feature importance
confirms that the classifier relies on the same musical dimensions—texture, melody, rhythm, and harmony—regardless of taxonomy family
or annotator origin.

\section{Discussion}

The results establish that affective annotations of 18th-century opera arias are reflected within the symbolic musical feature space across all human schemes and most LLM conditions, though signal strength and significance vary substantially across taxonomy families and models. 

Each human scheme exceeds the dummy baseline significantly ($p \leq 0.010$), whereas 11 of the 16 LLM conditions do so. The picture is more nuanced than a simple model-superiority finding:
Gemma dominates in compact label spaces (HumanTax and PropSmallTax), while
Phi-4 matches or outperforms Gemma in larger vocabularies (DescartesTax and
PropLargeTax). The clearest divergence is LLM-DescartesTax, where
Phi-4 exceeds the human maximum (skill = 0.050) while Gemma fails to reach
significance (skill = 0.008, $p = 0.348$) despite nearly identical raw F1
values. This suggests that model choice interacts with taxonomy complexity
in ways that are not reducible to general capability differences. 

Gemma re-annotation of AriEmozione~1 more than doubles human skill under the same label set (0.112 vs.\ 0.045), while Gemma's Proposed-Small taxonomy achieves skill = 0.064; a meaningful gap, suggesting that for Gemma, the human-defined AriEmozione label space provides useful semantic constraints that make the resulting annotations more recoverable from musical features. For Phi-4, by contrast, performance is less sensitive to whether the taxonomy is human-defined or self-generated. This may reflect how each model's training distribution represents Western art music affect terminology---a productive direction for future work. The Annotator~B results qualify this picture: neither model improves on the human baseline (0.036) under Annotator~B's taxonomy (Gemma: 0.017; Phi-4: 0.014). The effect of taxonomy design thus depends not only on the taxonomy itself, but on how consistently a given model can populate it.

The negative silhouette coefficients across all conditions reflect high within-category variance, which prevents cohesive cluster formation even when classifiers successfully identify discriminative boundaries between affects. In Baroque opera repertoire, compact cluster structure is therefore an unreliable proxy for affective annotation quality in our symbolic feature space, as meaningful classification boundaries do not imply geometric clustering.

% The per-label breakdown confirms this signal is genuine: in nearly every
% condition the modal label sits at or below chance, with skill carried by a few
% medium-prevalence labels (e.g.\ AriEmozione~1 \textit{sadness}, $-0.006$;
% Gemma's modal \textit{sadness} under LLM-DescartesTax, $-0.222$, the study's
% lowest). The most frequent affect thus adds little skill beyond its base rate,
% while marked affects (\textit{fear}, \textit{anger}, \textit{admiration}) are
% recovered more distinctively---so skill does not simply track the dominant
% label's predictability.

Three further considerations bear on the interpretation of the low absolute
skill levels. First, while conditions hold the input label space constant, effective
$K$ after filtering differs (e.g., AriEm1$\times$Phi-4:
$K=5$ vs.\ human $K=6$). Skill normalises for cardinality and imbalance, but cross-condition
comparisons remain partially confounded by how each annotator populates the
label space, and may not fully separate label-space validity from vocabulary
predictability. Accordingly, our aim is less to rank annotators or taxonomies
than to characterise the signal recoverable under each design. Second, the symbolic feature representation—Nattiez's neutral level \cite{nattiez1990music}—may not adequately capture the musical dimensions through which 18th-century composers most directly encoded affective content: ornamentation, continuo realisation, and tempo nuance are central to Baroque expressive practice but are either absent or only partially recoverable from symbolic notation. Third, it remains an open question whether the \textit{Affektenlehre} operated primarily at the compositional level in any prescriptive sense. It is possible that the theory of affects functioned as much as a guide for performers—directing expressive delivery, ornamentation, and tempo \cite{quantz1752, tarling2004}—as it did as a framework shaping compositional choices and at the level captured by the symbolic features used. If so, the weak and diffuse signal recovered here may accurately reflect the relationship between affect and musical structure in this repertoire rather than a limitation of annotation or feature design---a hypothesis that future work combining symbolic and performance-derived features could test more directly.

For the MIR community, the practical implication is that model selection
deserves at least as much attention as label engineering: a capable model
annotating a simple label space can outperform a less reliable model
annotating a carefully designed expert taxonomy. None of the evaluated
schemes achieves performance that would support reliable affective retrieval,
and the paper is best understood as a benchmark identifying the dominant sources of variance in annotation quality.

For musicology, the consistent negativity of silhouette coefficients across 
all 19 conditions offers quantitative evidence that Baroque composers 
realised the same affect through musically heterogeneous strategies. 
The Didone Corpus, by holding the dramatic and textual stimulus
constant across dozens of settings, makes this heterogeneity directly
measurable: the within-category variance that prevents cluster 
formation is not annotation noise but compositional individuality—a finding now empirically established at an unprecedented breadth in historical musicology. Also notable is the positive finding: the emotional content of the libretto --- as interpreted through both human and LLM annotation,
without access to the musical score --- is reflected in the symbolic
musical feature space in 14 out of 19 conditions. This suggests that the affective cues embedded in Metastasio's texts were mirrored in conventional musical realisations consistently enough to enable greater-than-chance prediction, even if the strength of this effect remains modest. This is a computational contribution to the longstanding musicological question of how tightly the textual and musical dimensions of opera seria are coupled—a question that prior work has addressed analytically but has not yet systematically tested quantitatively at this scale.\footnote{Code and data: \url{https://github.com/carlosvaquero/ismir2026-RecoveringAffectiveSignals}}

\clearpage

\section{Acknowledgments}

This work was supported by the European Research Council (ERC) under the European Union's Horizon 2020 research and innovation programme [grant agreement No.~788986, project DIDONE].

The authors would like to thank the anonymous reviewers for their thoughtful comments and suggestions, which substantially improved the manuscript.

% For BibTeX users:
\bibliography{ISMIRtemplate}

\end{document}